\documentclass[conf]{new-aiaa}
\usepackage[utf8]{inputenc}

\usepackage{graphicx}
\usepackage{amsmath}
\usepackage[version=4]{mhchem}
\usepackage{siunitx}
\usepackage{longtable,tabularx}
\usepackage{multirow}
\usepackage{caption}
\usepackage{subcaption}
\title{GAN-Based Eddy-Viscosity Wall Model for Large Eddy Simulation of Periodic Hill Flow}

\author{Takumi Endo\footnote{PhD Student, Chair of Aerodynamics and Fluid Mechanics, 
Technical University of Munich, Boltzmannstr.\ 15, 85748 Garching bei M\"{u}nchen, Germany.} and Thomas Indinger\footnote{Prof. Dr.-Ing. habil., Chair of Aerodynamics and Fluid Mechanics, Technical University of Munich, Boltzmannstr.\ 15, 85748 Garching bei M\"{u}nchen, Germany.}}
\affil{Chair of Aerodynamics and Fluid Mechanics, Technical University of Munich, Boltzmannstr.\ 15, 85748 Garching bei M\"{u}nchen, Germany}

\begin{document}

\maketitle

\begin{abstract}
In the development of fluid machinery involving high-Reynolds-number flows, such as aircraft and automobiles, high-fidelity simulations are required; however, their computational cost remains a significant challenge. One approach to address this issue is to use wall models, which model the near-wall region where fine-scale flow structures must be resolved. In this study, we propose a wall model based on a Generative Adversarial Network (GAN) to address the limitations of existing wall models in flows with pressure gradients. The GAN was selected because it can capture high-wavenumber features while maintaining a low inference cost and has been widely applied to inverse problems in fluid mechanics. We constructed wall models for two periodic hill flows with different hill-shape parameters ($\boldsymbol{\alpha = 1}$ and $\boldsymbol{\alpha = 0.5}$). The model input consists of patches containing velocity fields, pressure gradients, friction velocity, and wall-normal distance, all non-dimensionalized by a reference velocity and length. The output is the streamwise and spanwise wall shear stress over the central region, which is applied locally as a boundary condition to the Large Eddy Simulation (LES) solver.
The proposed method was compared against wall-under-resolved LES without a wall model and a log-law-based wall model. For $\boldsymbol{\alpha = 1}$, the proposed method demonstrated superior accuracy over both methods across all flow regions. In particular, the separation-length error relative to direct numerical simulation decreased from $\boldsymbol{30.64\%}$ for LES without a wall model and $\boldsymbol{29.16\%}$ for LES with a log-law-based wall model to $\boldsymbol{9.65\%}$ with the proposed method. For $\boldsymbol{\alpha = 0.5}$, the good agreement in the velocity profiles was also achieved; however, the quantitative evaluation of the separation region suggested that further training is required. In terms of computational cost, the proposed method requires only around $\boldsymbol{2.0\%}$ of the wall-resolved LES. Future work should examine alternative coupling formulations, such as a body-force coupling with relaxation, and validation for geometrically more complex configurations.
\end{abstract}

\section{Nomenclature}
{\renewcommand\arraystretch{1.0}
\noindent\begin{longtable*}{@{}l @{\quad=\quad} l@{}}
$x, y, z$               & streamwise, wall-normal, and spanwise directions \\
$u, v, w$               & velocity components in $x$, $y$, $z$ directions \\
$t$               & time \\
$L_x, L_y, L_z$         & geometry lengths in $x$, $y$, $z$ directions \\
$u_1$                   & wall-parallel velocity at the first grid point from the wall \\
$y_1$                   & wall-normal distance at the first grid point from the wall \\
$u_\tau$                & friction velocity \\
$U_\infty$, $U_b$       & bulk velocity (reference velocity) \\
$\tau_w$                & wall shear stress \\
$\tau_{wx}, \tau_{wz}$  & streamwise and spanwise components of wall shear stress \\
$\tau_{ij}$             & subgrid-scale (SGS) stress tensor \\
$\widetilde{S}_{ij}$    & resolved-scale strain rate tensor \\
$\nu_{sgs}$             & subgrid-scale eddy viscosity \\
$\nu_t$                 & eddy viscosity \\
$\kappa$                & von K\'{a}rm\'{a}n constant \\
$H$                     & hill height (reference length) \\
$Re$                    & Reynolds number \\
$\widetilde{A}$         & filtered value of $A$ \\
$A^+$                   & $A$ normalized by $u_\tau$ and $\nu$, i.e., $A^+ = A\,u_\tau / \nu$ \\
\end{longtable*}}

\section{Introduction}
\lettrine{A}{ccurate} prediction of near-wall turbulent structures is of critical importance in the aerodynamic design of engineering applications such as aircraft and automobiles \cite{bose2018wall,slotnick2014cfd, ahmed_salient_1984}. Direct Numerical Simulation (DNS) is the most reliable approach for numerically analyzing such high-Reynolds-number turbulent flows; however, it requires a large number of grid points proportional to $Re^{9/4}$ to resolve down to the Kolmogorov scale, making it computationally prohibitive at Reynolds numbers relevant to industrial applications \cite{pope_turbulent_2001}. Large Eddy Simulation (LES), on the other hand, significantly reduces computational cost by directly resolving only large-scale eddies while modeling sub-grid-scale motions. Nevertheless, LES still requires a large number of grid points proportional to $Re^{13/7}$ to resolve the fine turbulent structures in the region near the wall and thus remains computationally demanding for full-scale engineering simulations \cite{choi_effects_1994}.

To reduce the high computational cost associated with resolving the near-wall region, wall-modeled large-eddy simulation (WMLES) has been widely adopted. WMLES approaches can be broadly categorized into two classes: hybrid models and wall-shear-stress models. In hybrid models, the near-wall region is treated with the Reynolds-averaged Navier–Stokes (RANS) equations, while the outer region is resolved using LES. However, these methods often struggle to achieve a smooth, consistent coupling between the RANS and LES regions \cite{travin_physical_2002, temmerman_combined_2003}.
In contrast, wall-shear-stress models do not explicitly resolve the near-wall flow. Instead, the wall shear stress is modeled and imposed as a boundary condition. The most common approach within this class is the equilibrium wall model, which estimates the wall shear stress under the assumption that the mean near-wall velocity profile follows the logarithmic law \cite{piomelli_new_1989}. This assumption is generally valid for attached boundary layers, and such models are known to reproduce the mean wall shear stress with reasonable accuracy in these conditions.
However, in flows with separation and reattachment under adverse pressure-gradients, the log-law assumption fundamentally breaks down. In separated regions, the wall shear stress can even reverse sign, a behavior that log-law-based models cannot capture \cite{park2017wall}. Consequently, accurately modeling complex flows with strong pressure gradients remains a central challenge in wall modeling for LES.

In recent years, machine-learning-based wall models have been proposed to address this challenge due to their capability of capturing the non-linear features. Approaches utilizing feedforward neural networks (FFNN) \cite{yang_predictive_2019, huang_wall-modeled_2019, zhou_wall_2021, lozano2023machine, maejima_physics-informed_2024, ma2025machine}, convolutional neural networks (CNN) \cite{tabe_jamaat_priori_2023, tabe_jamaat_posteriori_2024}, and reinforcement learning (RL) \cite{bae_scientific_2022, zhou2023wall} have been reported, in which the wall shear stress is predicted from flow field information on coarse grids and is fed back into CFD solvers. However, many of these methods have been validated only in flat-plate channel flows or zero-pressure-gradient boundary layers, and their application to flows with separation under pressure gradients remains limited \cite{lozano2023machine, ma2025machine}.

In the present study, a wall model based on a Generative Adversarial Network (GAN) proposed by Goodfellow et al. \cite{goodfellow_generative_2014} is presented, and its effectiveness is assessed in separated flows with pressure gradients. GANs are known to better preserve high-wavenumber components compared to CNNs trained with MSE loss alone in the field of image generation \cite{ledig_photo-realistic_2017}, and have also been reported to achieve high accuracy in fluid mechanics applications such as flow field estimation \cite{cuellar_effects_2024, li2023multi}, modeling \cite{yan2023local}, and super-resolution \cite{fukami_super-resolution_2023}. Endo et al. \cite{Endo2025ETMM} constructed a wall model using GANs, but their validation was limited to Channel Flow. In the adversarial training framework adopted in the present study, the discriminator is trained to distinguish between the generated wall shear stress field and the reference data, thereby encouraging the generator to produce realistic wall shear stress fields that retain spatially high-frequency structures. Furthermore, since inference is completed in a single forward pass through the trained model, the proposed approach offers computational efficiency well-suited for online coupling with an LES solver at each time step. The periodic hill flow at $Re = 5600$ is selected as the validation case, and the a posteriori predictions obtained with the proposed GAN-based wall model are evaluated through comparison with the equilibrium wall model.

\section{Numerical methods}

\subsection{Flow configuration and computational grids}

The present study considers the periodic hill flow.
In this configuration, the flow separates on the leeward side of the hill under an
adverse pressure gradient, reattaches in the flat-bottom region, and accelerates
under a favorable pressure gradient on the windward slope.
Because regions in which the equilibrium assumption underlying conventional wall
models breaks down coexist with regions in which it remains valid within a single
computational domain, this flow is well-suited for assessing wall models under
pressure gradients.
The availability of DNS reference data \cite{krank2018direct, xiao_flows_2020}
is likewise important for the validation carried out here.

\begin{figure}[h]
    \centering
    \includegraphics[width=0.9\textwidth]{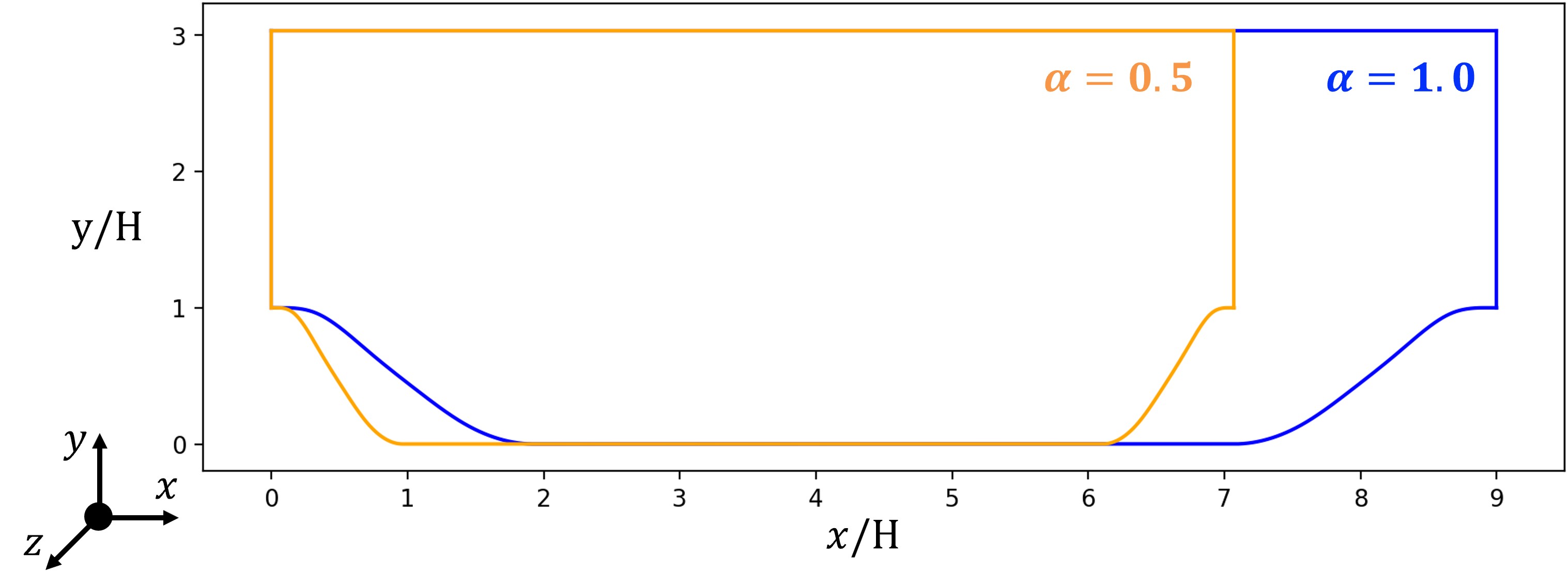}
    \caption{Computational domains for the hill shape parameters $\boldsymbol{\alpha = 0.5}$ and $\boldsymbol{1.0}$.}
    \label{fig:domain}
\end{figure}

The geometry follows the definition of Xiao et al.~\cite{xiao_flows_2020}, in which
the streamwise domain length is prescribed as a function of the hill shape
parameter $\alpha$:
\begin{equation}
    \frac{L_x}{H} = 3.858\alpha + 5.142
    \label{eq:domain_length}
\end{equation}
where $H$ denotes the hill height. Two geometries, $\alpha = 1.0$ and $\alpha = 0.5$,
are considered, both at a Reynolds number of $Re = U_\infty H / \nu = 5600$.
Periodic boundary conditions are imposed in the streamwise and spanwise directions,
no-slip conditions are applied at the top and bottom walls, and a streamwise pressure gradient source term is introduced so as to maintain a constant flow rate.
The computational domain is shown in Fig.~\ref{fig:domain}, and the grid parameters
are summarized in Table~\ref{tab:grid}.

\begin{table}[h]
    \centering
    \caption{Grid parameters for each simulation.}
    \label{tab:grid}
    \begin{tabular}{lcccccc}
        \hline
        Method & $Re$ & $\alpha$ & $L_x \times L_y \times L_z$ & $N_x \times N_y \times N_z$ & $\Delta y_{1,\min}^+$ & $\Delta y_{1,\max}^+$ \\
        \hline
        WRLES          & \multirow{4}{*}{5600} & \multirow{2}{*}{1.0} & \multirow{2}{*}{$9H \times 3.036H \times 4.5H$}    & $384 \times 192 \times 64$ & 0.79 & 2.54 \\
        WURLES / WMLES &                       &                      &                                                     & $96 \times 32 \times 16$   & 5.33 & 13.52 \\
        WRLES          &                       & \multirow{2}{*}{0.5} & \multirow{2}{*}{$7.07H \times 3.036H \times 4.5H$} & $384 \times 192 \times 64$ & 0.39 & 2.63 \\
        WURLES / WMLES &                       &                      &                                                     & $96 \times 32 \times 16$   & 2.76 & 12.39 \\
        \hline
    \end{tabular}
\end{table}

In the present study, a Wall-Resolved LES (WRLES) with sufficient near-wall
resolution serves as the reference solution, and a Wall-Under-Resolved LES (WURLES)
on a coarse grid provides the starting point.
On the same coarse grid, a conventional log-law-based wall model (CWMLES) and the
proposed GAN-based wall model (GWMLES) are applied.
Taking the DNS setup of Xiao et al.~\cite{xiao_flows_2020} as the baseline, the grid
is coarsened by a factor of two in each direction for WRLES, and by factors of eight
in the streamwise and spanwise directions and twelve in the wall-normal direction
for the coarse-grid computations.

\subsection{Governing equations and numerical procedure}

The spatially filtered incompressible Navier--Stokes and continuity equations
\begin{equation}
    \frac{\partial \widetilde{u}_i}{\partial t}
    + \widetilde{u}_j \frac{\partial \widetilde{u}_i}{\partial x_j}
    = -\frac{\partial \widetilde{p}}{\partial x_i}
    + \frac{1}{Re} \frac{\partial^2 \widetilde{u}_i}{\partial x_j \partial x_j}
    - \frac{\partial \tau_{ij}}{\partial x_j}
    \qquad
    \frac{\partial \widetilde{u}_i}{\partial x_i} = 0
    \label{eq:ns}
\end{equation}
are solved. Here $\tau_{ij}$ denotes the subgrid-scale (SGS) stress, which is modeled
through the eddy-viscosity approximation
$\tau_{ij} - \tau_{kk}\delta_{ij}/3 = -2\nu_{sgs}\widetilde{S}_{ij}$.
The Wall-Adapting Local Eddy-viscosity (WALE) model \cite{ducros_wall-adapting_1998}, which provides appropriate decay of the eddy viscosity near walls, is employed as the SGS model.

The computations are carried out with the finite-volume solver
OpenFOAM-v2206 \cite{openfoam2206}. Second-order schemes are used for spatial
discretization, and a second-order implicit scheme is used for time integration.

The conventional wall model used for comparison is constructed with the OpenFOAM
library of Mukha et al.~\cite{mukha2019library}. The logarithmic law
\begin{equation}
    u_1^+ = \frac{1}{\kappa} \ln y_1^+ + B,
    \qquad \kappa = 0.4,\ B = 5.5
    \label{eq:loglaw}
\end{equation}
is imposed on the wall-parallel velocity $u_1$ at the first cell center and the
wall-normal distance $y_1$ to obtain the friction velocity $u_\tau$, and the wall
shear stress $\tau_w = \rho u_\tau^2$ is prescribed as a boundary condition.
While this formulation is computationally efficient, it presupposes local equilibrium
near the wall, an assumption that does not hold in flows involving separation and
reattachment.
Note that the first cell center lies at $\Delta y_1^+ \approx 3$--$14$
(Table~\ref{tab:grid}), i.e.\ largely below the logarithmic region; the performance
of this baseline therefore also reflects the sampling location, not only the
equilibrium assumption.

\subsection{Validation of the baseline simulations}
\label{sec:validation}

Prior to assessing the proposed method, the validity of WRLES as a reference solution and the extent to which the coarse-grid computations (WURLES, CWMLES) deviate from it are examined.

\begin{figure}[h]
    \centering
    \includegraphics[width=1.0\textwidth]{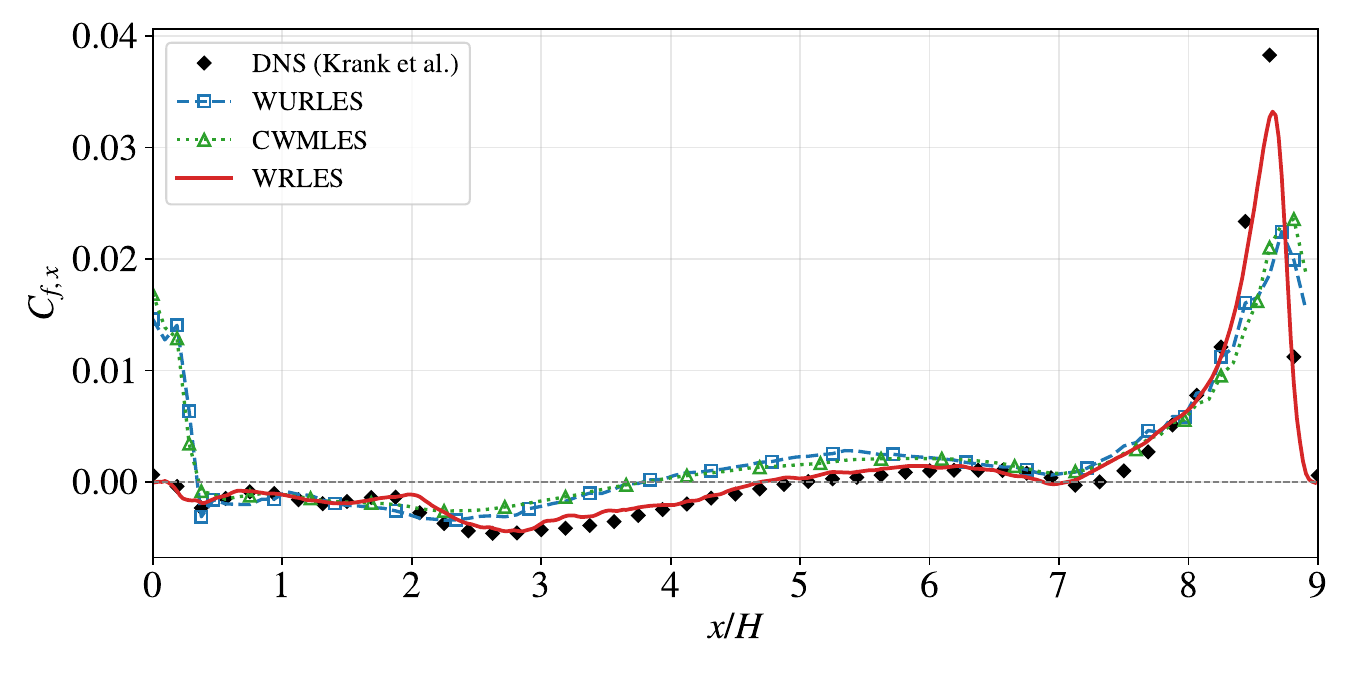}
    \caption{Streamwise skin friction coefficient at $\boldsymbol{\alpha = 1.0}$, $\boldsymbol{Re = 5600}$.
    Black diamonds: DNS of Krank et al.~\cite{krank2018direct}; 
    blue dashed line with open squares: WURLES; green dotted line with open triangles: CWMLES; red solid line: WRLES.}
    \label{fig:validation}
\end{figure}

Fig.~\ref{fig:validation} shows the distribution of the streamwise skin friction
coefficient $C_{f,x} = 2\tau_{wx}/(\rho U_\infty^2)$ at $\alpha = 1.0$.
Black diamonds denote the DNS of Krank et al.~\cite{krank2018direct}, the blue dashed line with open squares WURLES, the green dotted line with open triangles CWMLES, and the red solid line the present WRLES.
WRLES reproduces the DNS distribution both in terms of the sign-change locations of
$C_{f,x}$ in the separated region and in terms of the position and magnitude of the
peak on the windward slope, confirming its validity as the reference solution.
WURLES, in contrast, places the reattachment location substantially too far upstream, and the peak on the windward slope is overpredicted and shifted downstream.
CWMLES offers almost no improvement over WURLES.

The separation point $x_\mathrm{sep}$ is defined as the location at which $C_{f,x}$
changes sign from positive to negative, the reattachment point $x_\mathrm{reat}$ as
the location at which it returns from negative to positive, and the separation length
$L_\mathrm{sep}$ as the difference between the two.
The same rule is applied to all methods and cases: sign changes of $C_{f,x}$ spanning
less than one coarse-grid cell ($\Delta x \approx 0.09H$) are disregarded, and when
several separation regions remain within a cluster, the pair of adjacent separation
and reattachment points enclosing the largest interval is taken.
The values obtained for each method are summarized in Table~\ref{tab:separation}.

\begin{table}[h]
\centering
\caption{Separation point, reattachment point, and separation length at $\boldsymbol{Re = 5600}$, $\boldsymbol{\alpha = 1.0}$.
The error is computed relative to the DNS of Krank et al.~\cite{krank2018direct}.}
\label{tab:separation}
\begin{tabular}{lcccc}
\hline
Method & $x_\mathrm{sep}/H$ & $x_\mathrm{reat}/H$ & $L_\mathrm{sep}/H$ & Error (\%) \\
\hline
Krank et al.~\cite{krank2018direct} & 0.17 & 5.04 & 4.87 & ---      \\
WRLES                               & 0.12 & 4.98 & 4.86 & $-0.25$  \\
WURLES                              & 0.42 & 3.80 & 3.38 & $-30.64$ \\
CWMLES                              & 0.36 & 3.81 & 3.45 & $-29.16$ \\
\hline
\end{tabular}
\end{table}

The error of WRLES remains within $-0.25\%$.
WURLES and CWMLES, by contrast, yield errors of $-30.64\%$ and $-29.16\%$,
respectively, showing that applying a log-law-based wall model on the same coarse grid
does not meaningfully improve the prediction of the separation length.
Taking this systematic error of roughly $30\%$ as the starting point, the following sections evaluate the extent to which the proposed method reduces it.

\section{Wall modeling approaches}
In the present study, a GAN-based wall model is proposed for coarse-grid LES, in which the two components of wall shear stress ($\tau_{wx}$, $\tau_{wz}$) are directly inferred from the instantaneous flow field and fed back to the solver as boundary conditions for the eddy viscosity.

The GAN framework is based on the Wasserstein GAN with Gradient Penalty (WGAN-GP) framework \cite{gulrajani2017improved}. 
The generator adopts a U-Net architecture consisting of a two-stage encoder (32 and 64 channels), a bottleneck (128 channels), and a two-stage decoder with skip connections. 
The input is a $15 \times 15$ patch with 7 channels, where each channel corresponds to the following non-dimensional quantities:
\begin{equation}
    \frac{u}{U_\infty},\quad \frac{v}{U_\infty},\quad \frac{w}{U_\infty},\quad 
    \frac{\partial p / \partial x}{{U_\infty}^2/H},\quad \frac{\partial p/\partial z}{{U_\infty}^2/H},\quad 
    \frac{u_\tau}{U_\infty},\quad \frac{h_{wm}}{H}
\end{equation}
The output is an $8 \times 8$ patch with 2 channels, representing the non-dimensional values of $\tau_{wx}$ and $\tau_{wz}$. Each block consists of two layers of Conv2d $\to$ InstanceNorm $\to$ LeakyReLU(0.2), and the final output is obtained by cropping the central $8 \times 8$ region.

The discriminator functions as a Critic in the WGAN-GP framework, applying Spectral Normalization to four convolutional layers (16, 32, 64, and 64 channels), followed by a fully connected layer that outputs a scalar score. The input is the full-domain wall shear stress field of size $96 \times 16 \times 2$, and the discriminator distinguishes between the generator output (fake) and the WRLES reference data (real).

The discriminator loss $\mathcal{L}_D$ and the generator loss $\mathcal{L}_G$ are defined as follows:
\begin{equation}
    \mathcal{L}_D = \mathbb{E}[D(\text{fake})] - \mathbb{E}[D(\text{real})] + \lambda_{GP} \cdot GP
\end{equation}
\begin{equation}
    \mathcal{L}_G = -\mathbb{E}[D(\text{fake})] + \lambda_{mean} \cdot \mathcal{L}_{mean}
\end{equation}
where $\mathcal{L}_{mean}$ is the MSE loss applied to the spatial mean of the wall shear stress.

The training data set is constructed from the WRLES and WURLES computational results. In both cases, fully developed flow fields are used. Snapshots are collected over a time interval of $t U_\infty / H = 500$ for WRLES and $t U_\infty / H = 2500$ for WURLES, where the time is non-dimensionalized by the reference length and velocity. Snapshots are extracted at every time step for WRLES and every 5 time steps for WURLES, yielding 1000 samples in total for each case by combining the top and bottom wall shear stress fields. To eliminate temporal correlation, all samples are shuffled before training.

\begin{figure}[h]
\centering
\includegraphics[width=1\textwidth]{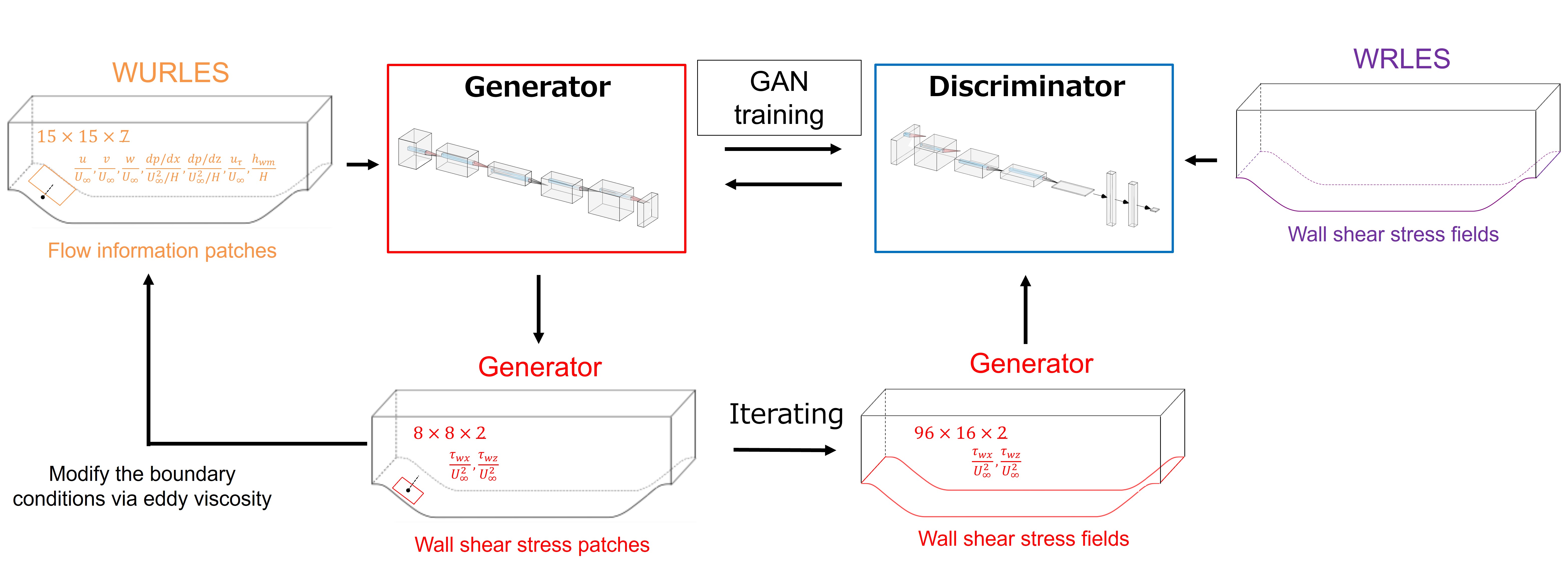}
\caption{Schematic of the wall modeling approach in the present study.}
\label{fig:wallmodeling}
\end{figure}

The overall training procedure is shown in Fig.~\ref{fig:wallmodeling}.
Patches of size $15 \times 15 \times 7$ extracted from WURLES are fed into the generator, which outputs wall shear stress patches of size $8 \times 8 \times 2$. 
This process is repeated over all wall grid points to construct a full wall shear stress field of size $96 \times 16 \times 2$, which is then provided to the discriminator as fake data. The real data are prepared by non-dimensionalizing the streamwise and spanwise components of the wall shear stress obtained from WRLES by the reference velocity, followed by spatial averaging over every $4 \times 4$ grid cells to coarsen the data to a size of $96 \times 16 \times 2$. 
The discriminator is trained to distinguish between the fake and real data, and the resulting gradients are backward-propagated to the generator.

Once the generator and discriminator are trained, the generator works for the wall model. At each LES time step, the 7-channel input data are constructed from the current velocity, pressure, and wall shear stress fields. A $15 \times 15$ patch centered at each of the $96 \times 16$ wall grid points is extracted and fed into the generator. By retaining only the central pixel of each output patch, the wall shear stress components ($\tau_{wx}$, $\tau_{wz}$) are obtained at all wall grid points. The predicted non-dimensional wall shear stress is then re-dimensionalized and used to update the wall boundary condition via the eddy viscosity, which is subsequently fed back into the next time step of the LES solver.

\section{Results and discussions}

\subsection{Wall model for $\boldsymbol{\alpha = 1}$ at $\boldsymbol{Re=5600}$}

\begin{figure}[h]
    \centering
    \includegraphics[width=1\textwidth]{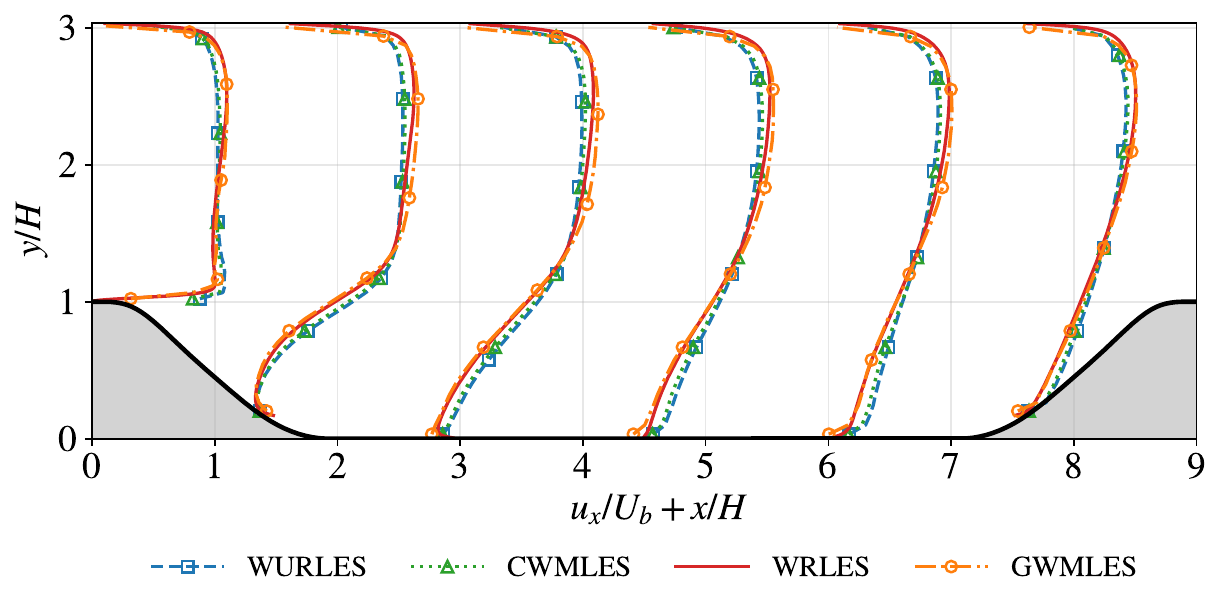}
    \caption{Mean streamwise velocity profiles at selected streamwise locations for $\boldsymbol{\alpha = 1.0}$ at $\boldsymbol{Re=5600}$.}
    \label{fig:umean1}
\end{figure}

Fig.~\ref{fig:umean1} presents the mean streamwise velocity profiles at
$x/H = 0,\ 1.5,\ 3.0,\ 4.5,\ 6.0,\ 7.5$ for the four cases: WRLES, WURLES, CWMLES,
and GWMLES.
The blue dashed line with open squares denotes WURLES, the green dotted line with
open triangles CWMLES, the red solid line WRLES, and the orange dash-dot line with
open circles the proposed GWMLES.
Overall, GWMLES exhibits closer agreement with WRLES than either WURLES or CWMLES.

In the adverse pressure-gradient region, GWMLES shows near-complete overlap with
WRLES from the first off-wall grid point to the outer flow, successfully reproducing
the negative streamwise velocity near the wall, i.e., the separation region.
In the bulk flow region, GWMLES slightly overpredicts the velocity compared with WRLES.

In the flat-bottom region, although the velocity at the first off-wall grid point in
GWMLES deviates slightly from WRLES, the overall profile remains in closer agreement
than those of WURLES or CWMLES.
This near-wall discrepancy is attributed to the transition from negative to positive
wall shear stress, during which the near-wall flow structure changes rapidly and is
inherently difficult to model.

In the favorable pressure-gradient region, GWMLES agrees well with WRLES across all
wall-normal positions and clearly outperforms the other methods.

The same wall model is also applied to the top wall, where no streamwise pressure
gradient is present. Even under this configuration, GWMLES shows better agreement
with WRLES than either WURLES or CWMLES.

The proposed wall model incorporates a richer set of input features than conventional
approaches, including the pressure gradient, friction velocity, and the wall-normal
location of the input plane. This richer input space is considered to contribute to
the improved predictive accuracy observed across all flow regions.

\begin{figure}[h]
    \centering
    \includegraphics[width=1\textwidth]{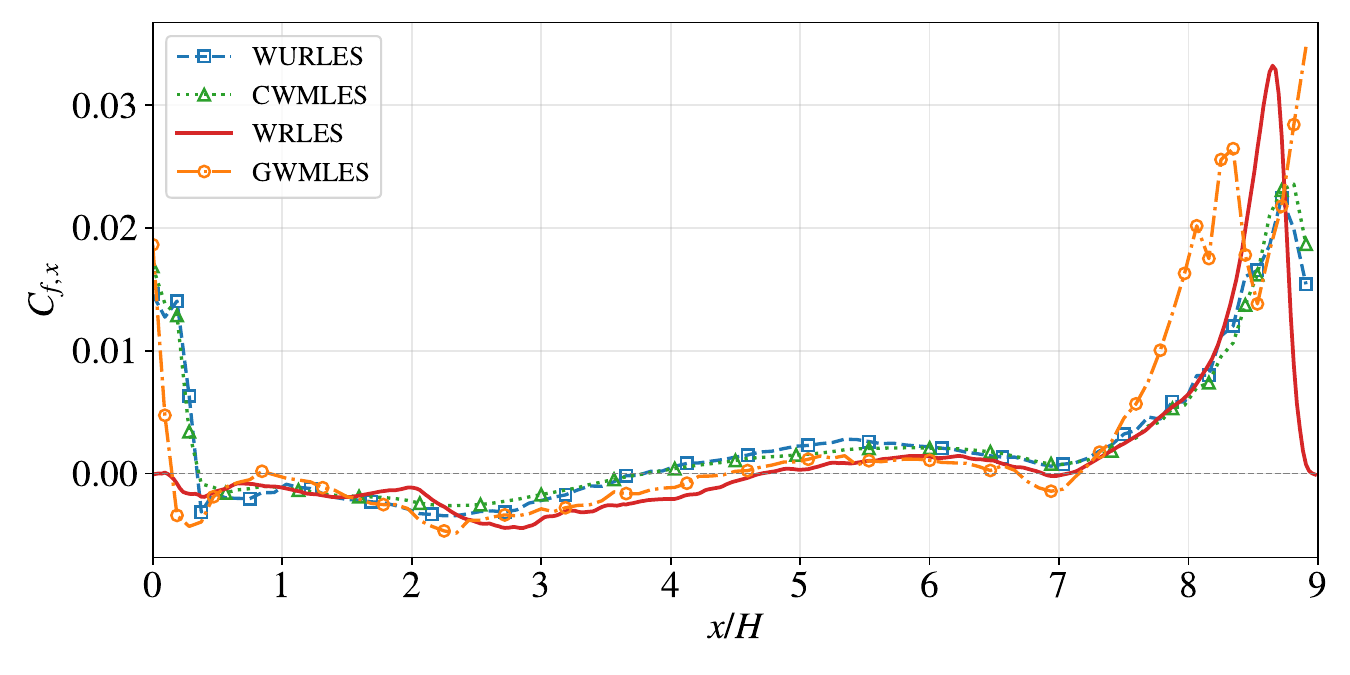}
    \caption{Distribution of the skin friction coefficient for each method for $\boldsymbol{\alpha = 1.0}$ at $\boldsymbol{Re=5600}$.}
    \label{fig:cf}
\end{figure}

Fig.~\ref{fig:cf} shows the distribution of the skin friction coefficient $C_f$.
While GWMLES tends to overpredict $C_f$ across the domain, the streamwise location of
the peak is in reasonable agreement with that of WRLES.
CWMLES, in contrast, performs relatively well for $x/H < 7$ but fails to capture the
post-reattachment peak.

In addition to the skin friction distributions, the separation and reattachment points
are compared, using the rule defined in Section~\ref{sec:validation}.
The predicted locations are summarized in Table~\ref{tab:separation1} together with
the DNS and WRLES.
The short sign change in $C_f$ observed in GWMLES between $x/H = 0.83$ and
$x/H = 0.87$ (Fig.~\ref{fig:cf}) spans less than one grid cell and is therefore
disregarded by this rule.

\begin{table}[h]
\centering
\caption{Comparison of separation point, reattachment point, and separation length at $\boldsymbol{Re = 5600}$ for the periodic hill flow ($\boldsymbol{\alpha = 1.0}$). The error is computed relative to the DNS of Krank et al.~\cite{krank2018direct}.}
\label{tab:separation1}
\begin{tabular}{lcccc}
\hline
Method & $x_\mathrm{sep}/H$ & $x_\mathrm{reat}/H$ & $L_\mathrm{sep}/H$ & Error (\%) \\
\hline
Krank et al.~\cite{krank2018direct} & 0.17 & 5.04 & 4.87 & ---      \\
WRLES                               & 0.12 & 4.98 & 4.86 & $-0.25$  \\
WURLES                              & 0.42 & 3.80 & 3.38 & $-30.64$ \\
CWMLES                              & 0.36 & 3.81 & 3.45 & $-29.16$ \\
GWMLES                              & 0.15 & 4.55 & 4.40 & $-9.65$\\
\hline
\end{tabular}
\end{table}

As shown in Table~\ref{tab:separation1}, GWMLES yields separation and reattachment
points substantially closer to the DNS than either WURLES or CWMLES, reducing the
separation-length error from $-29.16\%$ (CWMLES) to $-9.65\%$.

\subsection{Wall model for $\boldsymbol{\alpha = 0.5}$ at $\boldsymbol{Re=5600}$}
\label{sec:05}
\begin{figure}[h]
    \centering
    \includegraphics[width=1\textwidth]{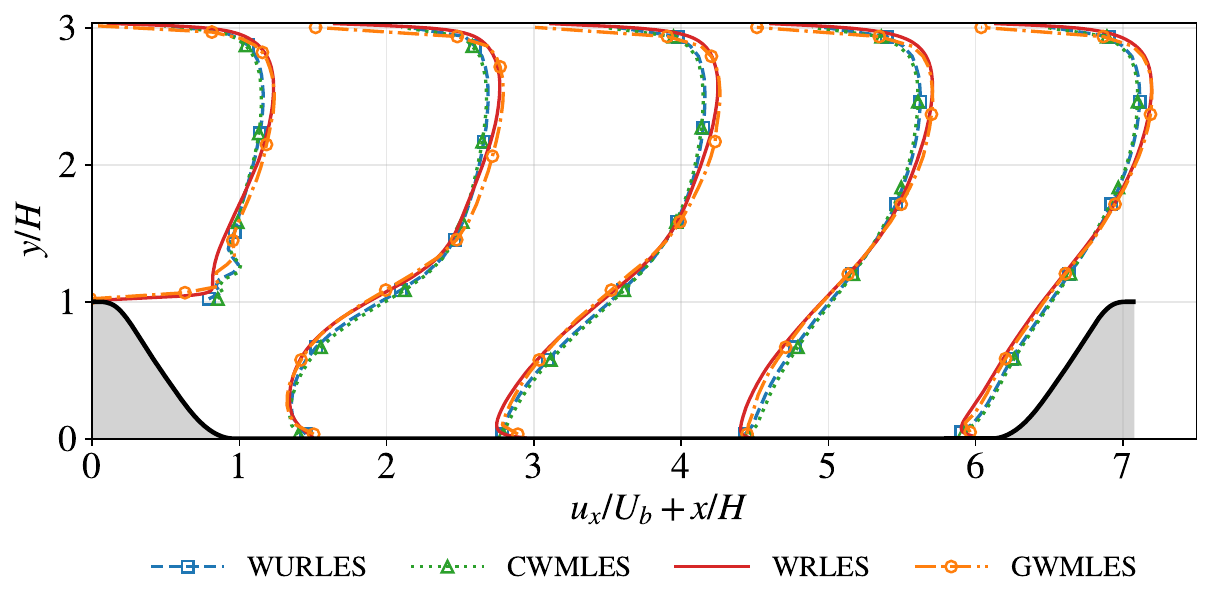}
    \caption{Mean streamwise velocity profiles at selected streamwise locations for $\boldsymbol{\alpha = 0.5}$ at $\boldsymbol{Re=5600}$.}
    \label{fig:umean05}
\end{figure}

Fig.~\ref{fig:umean05} shows the mean streamwise velocity profiles at
$x/H = 0,\ 1.5,\ 3.0,\ 4.5,\ 6.0$ for the four cases. The legend is identical to
that of Fig.~\ref{fig:umean1}.

In the adverse pressure-gradient region, GWMLES shows near-complete overlap with
WRLES from the first off-wall grid point to the outer flow, successfully reproducing
the negative streamwise velocity near the wall, i.e., the separation region.
In the bulk flow region, GWMLES exhibits slightly higher velocities than WRLES,
consistent with the trend observed for $\alpha = 1$.

In the flat-bottom region, the velocity at the first off-wall grid point in GWMLES
deviates somewhat from WRLES, indicating that the negative wall shear stress is not
adequately predicted. The overall trend, nevertheless, remains in closer agreement
with WRLES.

In the favorable pressure-gradient region, GWMLES agrees well with WRLES across all
wall-normal positions and outperforms the other methods, although the discrepancy
with WRLES is larger than in the other regions.
This suggests that further training is required for configurations with hill slopes
steeper than those of $\alpha = 1$.

The same wall model is also applied to the top wall, where no streamwise pressure
gradient is present. Even under this configuration, GWMLES shows closer agreement
with WRLES than either WURLES or CWMLES, consistent with the results obtained for
$\alpha = 1$.

The richer set of input features incorporated in the proposed wall model---the
pressure gradient, friction velocity, and the wall-normal position of the input
plane---is considered to contribute to the improved predictive accuracy observed
across all flow regions.

\begin{figure}[h]
    \centering
    \includegraphics[width=1\textwidth]{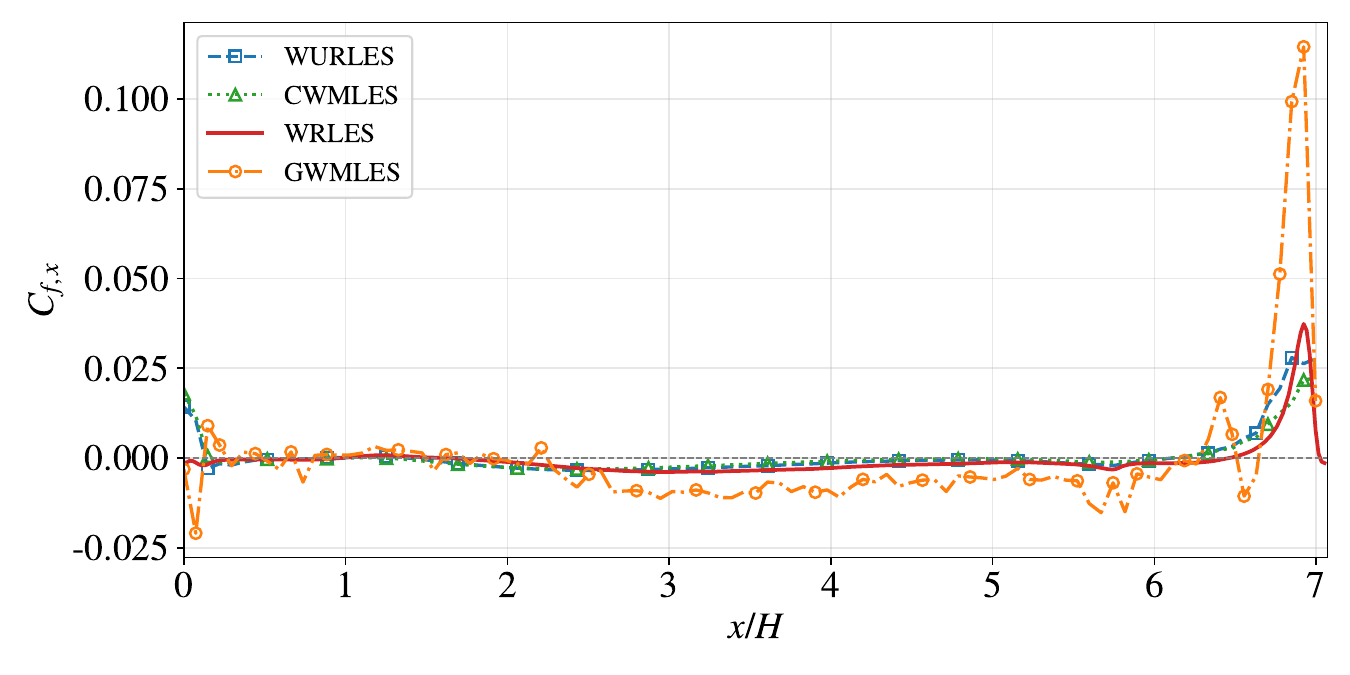}
    \caption{Distribution of the skin friction coefficient for each method for $\boldsymbol{\alpha = 0.5}$ at $\boldsymbol{Re=5600}$.}
    \label{fig:cf05}
\end{figure}

Fig.~\ref{fig:cf05} shows the distribution of the skin friction coefficient $C_f$.
In the adverse pressure-gradient region, GWMLES deviates substantially from WRLES.
The steeper slope relative to the $\alpha = 1$ case suggests that the training under
strong adverse pressure gradients is insufficient.
In the flat-bottom region, GWMLES yields more strongly negative values than WRLES.
In the favorable pressure-gradient region, GWMLES tends to overpredict $C_f$, but the
streamwise location of the peak is in reasonable agreement with WRLES; the
reattachment location is also markedly closer to WRLES than those of WURLES and
CWMLES.

Overall, the amplitude of $C_f$ predicted by GWMLES is larger than that of WRLES.
Two factors may account for this.
First, the predicted wall shear stress is imposed through the eddy viscosity, and
$\nu_{t,w} = \tau_w y_1 / |u_1| - \nu$ becomes singular as $|u_1| \to 0$.
Since $u_1$ changes sign in the vicinity of the separation and reattachment points,
small errors in the prediction are amplified into large variations of $\nu_{t,w}$.
For $\alpha = 0.5$, where two separation regions exist and $C_f$ crosses zero more
often than for $\alpha = 1.0$, this effect becomes more pronounced.
Second, the present coupling updates the boundary condition at every time step
without relaxation, so that the scatter contained in the instantaneous predictions of
the generator accumulates in the solution without attenuation.
These issues originate from the coupling procedure rather than from the accuracy of
the wall-stress prediction itself, and alternative formulations---such as a body-force
coupling with relaxation---remain to be examined in future work.

In addition to the skin friction distributions, Table~\ref{tab:separation05} presents
a quantitative comparison of the separation region for each method.

\begin{table}[h]
\centering
\caption{Comparison of separation point, reattachment point, and separation length at $\boldsymbol{Re = 5600}$ for the periodic hill flow ($\boldsymbol{\alpha = 0.5}$). The error is computed relative to the $\boldsymbol{L_\mathrm{sep}/H}$ of WRLES.}
\label{tab:separation05}
\begin{tabular}{lcccc}
\hline
Method & $x_\mathrm{sep}/H$ & $x_\mathrm{reat}/H$ & $L_\mathrm{sep}/H$ & Error (\%) \\
\hline
WRLES   & 1.51 & 6.45 & 4.94 & ---  \\
WURLES  & 1.38 & 6.12 & 4.74 & $-3.99$  \\
CWMLES  & 1.23 & 6.12 & 4.88 & $-1.14$  \\
GWMLES  & 1.90 & 6.28 & 4.38 & $-11.33$  \\ 
\hline
\end{tabular}
\end{table}

For $\alpha = 0.5$, separation is found to occur in two distinct regions.
Table~\ref{tab:separation05} focuses solely on the separation arising in the adverse
pressure-gradient region.
CWMLES exhibits a smaller discrepancy than WURLES.
GWMLES, in contrast, captures the overall trend correctly but exhibits unphysical sign
changes in $C_f$, which are treated with the rule defined in
Section~\ref{sec:validation}.
In the main separation region, GWMLES predicts the reattachment point more accurately
than WURLES or CWMLES.

As discussed above, the unphysical fluctuations in $C_f$ arise because $C_f$ is
computed directly from the wall shear stress and therefore directly reflects the
output of the generator.
These fluctuations of the generator output suggest that further training is required
for $\alpha = 0.5$, where the hill slope is steeper than that of $\alpha = 1.0$.

\section{Computational cost analysis}

Table~\ref{tab:calculationtime} summarizes the wall-clock time for each method,
normalized to 16 cores and the physical time $T = t U_\infty / H = 100$.
All computations at $Re = 5600$ were performed on a workstation equipped with dual
Intel Xeon E5-2650 v4 processors (2.2 GHz, 48 threads in total).

\begin{table}[h]
\centering
\caption{Comparison of wall-clock time at $\boldsymbol{Re=5600}$ for the periodic hill flow ($\boldsymbol{\alpha = 1.0}$), normalized to 16 cores required to advance the physical time $\boldsymbol{T = t U_{\infty} / H = 100}$.}
\label{tab:calculationtime}
\begin{tabular}{lcccc}
\hline
Method & Wall-clock time & Ratio  \\
\hline
WRLES                               & 9:15:29 & 1.000 \\
WURLES                              & 0:00:51 & 0.002 \\
CWMLES                              & 0:00:56 & 0.002 \\
GWMLES                              & 0:11:18 & 0.020 \\
\hline
\end{tabular}
\end{table}

As shown in the table, WURLES and CWMLES require less than $0.2\%$ of the wall-clock
time of WRLES, owing to the coarser grid resolution.
The proposed GWMLES, including the cost of GAN inference, requires approximately
$2.0\%$ of the wall-clock time of WRLES.
These results demonstrate that GWMLES achieves a substantial reduction in
computational cost relative to WRLES while providing improved predictive accuracy over
both WURLES and CWMLES.

\section{Conclusions}

In this study, a wall model based on a GAN was
developed to address the limitations of existing wall models in flows with pressure
gradients.
The GAN was selected because it can capture high-wavenumber features while maintaining
a low inference cost, and has been widely applied to inverse problems in fluid
mechanics.
Wall models were constructed for two periodic hill flows with different hill
amplitudes ($\alpha = 1$ and $\alpha = 0.5$).
The model input consists of $15\times15$ patches containing velocity fields, pressure
gradients, the friction velocity, and the wall-normal distance, all
non-dimensionalized by a reference velocity and a reference length.
The output is the streamwise and spanwise wall shear stress over the central
$8\times8$ region, which is applied locally as a boundary condition in the CFD solver.

The results for $\alpha = 1$ and $\alpha = 0.5$ were compared against WRLES, WURLES,
and CWMLES.
For $\alpha = 1$, the velocity profile comparisons showed that GWMLES achieved better
agreement with WRLES than both WURLES and CWMLES across all regions, including the
adverse pressure-gradient region, the flat-bottom region, and the favorable
pressure-gradient region.
In the streamwise distribution of the skin friction coefficient, minor discrepancies
with WRLES were observed for all three methods; GWMLES, however, captured the peak
location reasonably well.
Finally, a quantitative comparison of the separation region was carried out.
Relative to the DNS, the separation-length error was $-30.64\%$ for WURLES and
$-29.16\%$ for CWMLES, whereas the proposed method reduced this error to $-9.65\%$.

For $\alpha = 0.5$, the velocity profile comparisons likewise showed that GWMLES
achieved better agreement with WRLES than WURLES and CWMLES across all regions,
including the adverse pressure-gradient, flat-bottom, and favorable pressure-gradient
regions.
In the streamwise distribution of the skin friction coefficient, GWMLES captured the
peak location reasonably well but exhibited a pronounced amplitude relative to WRLES.
This amplitude is attributed to the manner in which the boundary condition is imposed
through the eddy viscosity, together with the accumulation of error arising from
updating at every time step.
Finally, a quantitative comparison of the separation region was carried out.
The reattachment point was predicted well, whereas the prediction of the separation
point, and consequently of the separation length, was insufficient.
This is attributed to the stronger adverse pressure gradient relative to
$\alpha = 1$.

The computational costs of the methods were also compared.
WURLES and CWMLES reduce the cost to less than $0.2\%$ of WRLES by using a coarser
grid, but at the expense of reduced accuracy.
The proposed GWMLES requires approximately $2.0\%$ of the wall-clock time of WRLES;
this is higher than WURLES and CWMLES owing to the cost of GAN inference, yet still
represents an order-of-magnitude reduction relative to WRLES.
For $\alpha = 1$, this cost reduction is accompanied by a substantial improvement in
accuracy over WURLES and CWMLES; for $\alpha = 0.5$, the improvement is limited to the
mean velocity profiles and the reattachment point.

Future work should address the following.
First, the manner in which the boundary condition is imposed and the 
frequency at which it is updated require further examination; a 
body-force formulation with relaxation, which avoids the singularity 
discussed in Section \ref{sec:05}, is examined in a companion study by the 
authors~\cite{endo2026patch}.
Second, validation for geometrically more complex configurations, such 
as the Ahmed body, is needed. In the present study, the model is 
evaluated for the periodic hill configuration only.

\section*{Acknowledgments}
Takumi Endo thanks the Studienstiftung des deutschen Volkes for financial support. Takumi Endo gratefully acknowledges the computational and data resources provided by the Leibniz Supercomputing Centre (www.lrz.de). In the preparation of this manuscript, Takumi Endo used Grammarly for grammar checking and AI-assisted tools (ChatGPT/Claude) for language editing and revision. All content was reviewed and verified by Takumi Endo, who is responsible for the accuracy and integrity of the work.

\bibliography{sample2}

\end{document}